\documentclass[runningheads]{llncs}
\usepackage{makeidx}
\usepackage{multirow}
\usepackage{graphicx}
\usepackage{tabularx}
\usepackage{array}
\usepackage{amsmath}
\usepackage{amssymb}
\usepackage{amsfonts}
\usepackage{url}
\usepackage[figuresright]{rotating}
\usepackage{arydshln}
\usepackage[vlined,boxed,commentsnumbered,ruled,linesnumbered]{algorithm2e}
\usepackage{caption}
\usepackage{subcaption}
\usepackage{lscape}
\usepackage{bm}
\usepackage{braket} 

\usepackage{amsthm}
\usepackage{float}
\usepackage{xspace}

\usepackage{booktabs} 
\usepackage{graphicx}
\usepackage{tikz}
\usetikzlibrary{arrows.meta,backgrounds,positioning}
\usepackage[colorlinks, citecolor=blue]{hyperref} 

\usepackage{listings}
\usepackage{color}

\newcommand{\GF}[1]{\mathbb{F}_{#1}}

\usepackage{pgfplots, pgfplotstable}
\usepgfplotslibrary{fillbetween}
\usetikzlibrary{patterns}

\newcommand{\aes} {{\sf AES}\xspace}
\newcommand{\aesgcm} {{\sf AES-GCM}\xspace}

\definecolor{oursblue}{rgb}{0.125,0.306,0.439}

\newcolumntype{C}{>{\centering\arraybackslash}X}

\definecolor{polyshade}{RGB}{190,232,200}
\definecolor{expshade}{RGB}{255,226,150}

\newcommand{\mb}{\ensuremath{\mathcal{B}}}
\newcommand{\ma}{\ensuremath{\mathcal{A}}}

\newcommand{\etal}{\textit{et~al.}\@\xspace}

\allowdisplaybreaks[4] 
\usepackage{soul}
\usepackage{autobreak}
\usepackage{pifont}
\usepackage{rotfloat}
\usepackage{ifsym}
\usepackage{bbding}
\usepackage{amsmath} 
\usepackage{mathtools}
\usepackage{lineno}

\usepackage{algpseudocode}
\usepackage{amssymb} 
\usepackage{booktabs}   
\usepackage{makecell}   
\usepackage{threeparttable}

\usepackage{arydshln}
\usepackage{amsthm}
\theoremstyle{definition}

\author{
    Qingliang Hou\inst{1} \and
    Liyuan Tang\inst{1} \and
    Xiaoyang Dong\inst{1}
}

\authorrunning{Q. Hou et al.}

\institute{
    Tsinghua University, Beijing, P. R. China\\
    \email{\{hql86c,xiaoyangdong\}@tsinghua.edu.cn, tangly22@mails.tsinghua.edu.cn}
}

\begin{document}
\title{Meet-in-the-Middle Meets Guess-and-Determine Rebound: Applications to \aes \\ (Preliminary Version)}

%
%
%
\titlerunning{}

\maketitle         

\begin{abstract}
Rebound attack is one of the most powerful cryptanalytic tool on \aes under the chosen-key setting. While guess-and-determine (GnD) rebound technique has recently advanced key-committing attack on \aesgcm and collision attack on {\sf AES-DM}, high-round inbound systems still suffer from dense non-linear cycles, severe backtracking excess in the GnD solver of Bouillaguet, Derbez, and Fouque.

In this paper, we propose a unified rebound attack framework that embeds Meet-in-the-Middle (MitM) inside the GnD inbound phase. This new framework utilizes the linearization of active Sbox, and supports both direct sliced MitM and quotient-space MitM which could efficiently break the non-linear cycles and eliminate backtracking excess. 
Based on this framework, we achieve significant \emph{practical breakthroughs} on \aes.
For the chosen-key distinguishers, we significantly reduce the time complexity of 9-round {\sf AES-128} from $2^{55}$ (Fouque \etal, CRYPTO 2013) to $2^{43.8}$, and the time complexity of full 14-round {\sf AES-256} from $2^{88}$ (Dong \etal, TOSC 2025) to our practical $2^{36}$.
For full $12$-round {\sf AES-192}, we discover a new sparse truncated differential trail and give the first practical chosen-key distinguisher in time of $2^{40}$. For {\textsf{Rijndael-256}}, we give a 13-round chosen-key distinguisher with time complexity of $2^{100.05}$.
For \aes-like hashing, we present the first practical free-start collision attack on 12-round {\sf AES-256-MMO/DM} in time of $2^{36}$.


\end{abstract}

\section{Introduction}
\subsubsection*{The Advanced Encryption Standard (\aes).}\cite{Daemen_AES} designed by Daemen and Rijmen and standardized by NIST in 2000, is one of the most widely deployed symmetric-key block ciphers in modern cryptography. 
Benefiting from its long-standing security under decades of cryptanalysis and high-performance instruction-set support on modern processors, \aes has been widely adopted as a fundamental building block for a wide range of cryptographic primitives, most notably, the hash functions constructed from secure PGV modes~\cite{PGV} and authenticated encryption (AE) schemes such as \aesgcm~\cite{NISTSP800-38D}.
\subsubsection*{Rebound Attack.}\cite{mendel_rebound} proposed by Mendel \etal at FSE 2009, is a powerful cryptanalysis tool on \aes under the chosen-key setting~\cite{DBLP:conf/crypto/BiryukovKN09}, in which the adversary have a full control over the key material. 
In the chosen-key distinguishing setting, Derbez \etal~\cite{INDO12Derbez} first combined the Super-Sbox technique~\cite{gilbert_supersbox,lamberger_supersbox} with rebound methods to distinguish $8$-round {\sf AES-128} and $9$-round {\sf AES-256}. Fouque \etal~\cite{DBLP:conf/crypto/FouqueJP13} subsequently advanced this to a $9$-round chosen-key distinguisher on {\sf AES-128} in $2^{55}$ time, leaving only a one-round gap to full {\sf AES-128}, while Zhu \etal~\cite{ACISP19Zhu} constructed chosen-key distinguishers for up to $9$-round {\sf AES-192}. Very recently, Dong \etal~\cite{dong2025chosen} reshaped the landscape by presenting the first full $12$-round chosen-key distinguisher on {\sf AES-192} in $2^{100}$ time alongside a full $14$-round distinguisher on {\sf AES-256} in $2^{88}$ time.

At CRYPTO 2025, Qin \etal~\cite{DBLP:conf/crypto/QinBD25} introduced the guess-and-determine (GnD) rebound attack by leveraging the GnD solver of Bouillaguet \etal~\cite{DBLP:conf/crypto/BouillaguetDF11} to solve constrained nonlinear equation systems in the inbound phase, and applied it to fixed-plaintext key-collision attacks on \aes, achieving practical results on up to $3$-round {\sf AES-128}, and quantum key collision attack on $6$-round {\sf AES-192} and $7$-round {\sf AES-256}.
At CRYPTO 2026, Tang \etal~\cite{DBLP:conf/crypto/TangQHD26} extended this methodology to multi-block classical and quantum collision attacks on {\sf AES-DM}, achieving the first quantum collision attack on full $14$-round {\sf AES-256-DM}. In a subsequent work, Tang \etal~\cite{TangFS-AES256} proposed a precomputation-based method to resolve probabilistic conflicts in the GnD phase via lookup tables, presenting an improved free-start collision attack on $12$-round {\sf AES-256-DM} as well as the first classical free-start collision attack on full $14$-round {\sf AES-256-DM}.

Despite these advances, state-of-the-art high-round results on \aes remain far from practical. This persistent gap stems from the main bottleneck: the recursive GnD solver~\cite{DBLP:conf/crypto/BouillaguetDF11} is well suited to small nonlinear systems; on large multi-round inbound systems with many variables and long propagation paths, it suffers severe backtracking excess and requires extensive manual restriction beforehand.

\subsubsection*{Our Contributions.} 
In this paper, we present a unified Meet-in-the-Middle (MitM) GnD rebound attack framework to overcome the limits of black-box solvers on large, multi-round systems. Specifically, we first invoke the GnD solver to derive a baseline GnD strategy and then systematically precondition and restructure the conflict equations via MitM through the following principles:
\begin{itemize}
    \item \textbf{Partition into Two Neutral Sets.}
    Starting from the baseline GnD strategy, we first linearize inbound active S-box transitions and apply Gaussian elimination to eliminate all purely linear state and key variables. 
    We then partition the remaining guessed variables into two independent neutral sets $\ma$ and $\mb$ whose internal deduction chains execute independently; whenever no nonlinear S-box straddles both sides, the conflict equations directly form a system of linear matching equations.
    \item \textbf{Direct Sliced MitM.}
    When residual nonlinear conflicts still couple $\ma$ and $\mb$, or when the neutral sets remain too large for direct table storage, we introduce an \emph{outer slicing subsystem} consisting of intermediate state bytes or a subset of the matching equations. Fixing each slice value simultaneously breaks cross-boundary nonlinear dependencies and deterministically deduces constrained variables within $\ma$ and $\mb$. Within each slice, the remaining constraints reduce to a cleanly decoupled inner linear matching system $F_\ma(a) = F_\mb(b)$, which is solved via table-based matching.
    \item \textbf{Quotient-Space MitM.}
    Assume that $m$-bit linear matching equations take the form $F_\ma(a) \oplus M\mathbf{v} = F_\mb(b)$ involving isolated linear variables $\mathbf{v} \in \GF{2}^k$ with $r = \operatorname{rank}(M) < m$, applying a quotient projection $\Pi \colon \GF{2}^m \to \GF{2}^{m-r}$ satisfying $\ker(\Pi) = \operatorname{Im}(M)$ compresses the matching condition into a $\mathbf{v}$-free $(m - r)$-bit filter, avoiding enumerating $\mathbf{v}$ or storing $\mathbf{v}$. Moreover, the entire $(k - r)$-dimensional affine subspace of valid vectors $\mathbf{v}$ can be algebraically recovered from every matched pair $(a, b)$ without losing any valid solution.
\end{itemize}

Applying this framework yields significant practical breakthroughs across all three variants of \aes, the results are summarized in Table \ref{tab:summary}. 
\begin{table}[htbp]
    \centering
    \caption{Summary of Attack Results on \aes{}, where CK denotes chosen-key.}
    \label{tab:summary}
    \begin{tabular}{clccccc}
    \toprule
    ~~ Target ~~~~~~~~& ~~~~~~Setting ~~~~~~& ~~Rounds & ~~Time & ~~Memory & Ideal Bound & Ref. \\
    \midrule
    \multirow{4}{*}{\textsf{AES-128}} & \multirow{4}{*}{CK Distinguisher}
      & 7/10 & $2^8$ & $2^8$ & $2^{64}$ & \cite{INDO12Derbez}\\
    & & 8/10 & $2^{13.4}$ & $2^{16}$ & $2^{31.7}$ & \cite{DBLP:conf/sacrypt/JeanNP13}\\
    & & 9/10 & $2^{55}$ & $2^{32}$ & $2^{68}$ & \cite{DBLP:conf/crypto/FouqueJP13}\\
    & & 9/10 & $2^{43.8}$ & $2^{16}$ & $2^{68}$ & Sec. \ref{sec:CK-AES}\\
    \midrule
    \multirow{4}{*}{\textsf{AES-192}} & \multirow{4}{*}{CK Distinguisher}
      & 8/12  & $1$ & $2^{16}$ & $-$ & \cite{ACISP19Zhu} \\
    & & 9/12  & $1$ & $2^{16}$ & $-$ & \cite{ACISP19Zhu} \\
    & & 12/12 & $2^{100}$ & $2^{32}$ & $2^{108}$ & \cite{dong2025chosen} \\
    & & 12/12 & $2^{40}$ & $2^{28}$ & $2^{62}$ & Sec. \ref{sec:CK-AES}\\
    \midrule
    \multirow{3}{*}{\textsf{AES-256}} 
    & \multirow{3}{*}{CK Distinguisher}
      & 9/14  & $2^{24}$ & $2^{16}$ & $2^{64}$ & \cite{INDO12Derbez}\\
    & & 14/14 & $2^{88}$ & $2^{32}$ & $2^{94}$ & \cite{dong2025chosen}\\
    & & 14/14 & $2^{36}$ & $2^{24}$ & $2^{94}$ & Sec. \ref{sec:CK-AES}\\
    \midrule
    {\textsf{Rijndael-256}} & CK Distinguisher & 13/14 & $2^{100.05}$ & $2^{24}$ & $2^{172.14}$ & Sec. \ref{sec:CK-rijndael}\\
    \midrule
    \multirow{4}{*}{\textsf{AES-256-DM}} & \multirow{4}{*}{Free-Start Collision}
      & 10/14 & $2^{49}$ & $-$ & $2^{64}$ & \cite{DBLP:conf/acisp/BaoGLP24}\\
    & & 12/14 & $2^{54}$ & $2^{24}$ & $2^{64}$ & \cite{TangFS-AES256}\\
    & & 12/14 & $2^{36}$ & $2^{32}$ & $2^{64}$ & Sec. \ref{sec:FS-AES}\\
    & & 14/14 & $2^{60}$ & $2^{24}$ & $2^{64}$ & \cite{TangFS-AES256}\\
    \bottomrule
    \end{tabular}
\end{table}

\section{Preliminary}
\subsection{Specification of \aes}
\begin{figure}[htbp]
	\centering
	\includegraphics[width=0.65\linewidth]{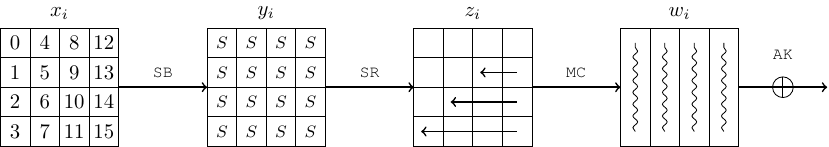}
	\caption{The round function of \aes}
	\label{fig:AES}
\end{figure}

\aes~\cite{Daemen_AES} operates on a $4 \times 4$ byte array in column-major order. As illustrated in Fig.~\ref{fig:AES}, the round function consists of four major transformations: \textsf{SubBytes} (\textsf{SB}), \textsf{ShiftRows} (\textsf{SR}), \textsf{MixColumns} (\textsf{MC}), and \textsf{AddRoundKey} (\textsf{AK}). The \textsf{MixColumns} transformation multiplies each column of the state by an MDS matrix. \aes has three variants, namely {\sf AES-128}, {\sf AES-192}, and {\sf AES-256}, with key lengths of 128 bits, 192 bits, and 256 bits, respectively.

\begin{figure}[htbp]
	\centering
	\begin{minipage}[t]{0.23\textwidth}
		\centering
		\includegraphics[width=1cm]{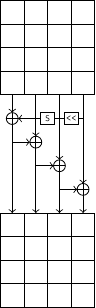}\\
		{\small {\sf AES-128}}
	\end{minipage}
	\begin{minipage}[t]{0.33\textwidth}
		\centering
		\includegraphics[width=1.8cm]{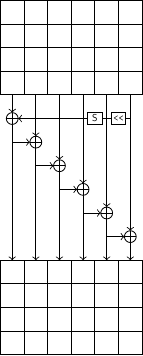}\\
		{\small {\sf AES-192}}
	\end{minipage}
	\begin{minipage}[t]{0.4\textwidth}
		\centering
		\includegraphics[width=2.2cm]{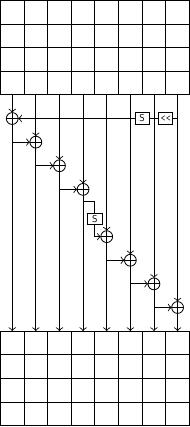}\\
		{\small {\sf AES-256}}
	\end{minipage}
	\caption{The key schedules of \aes.}
	\label{fig:key-AES}
\end{figure}

The key schedules for the three variants are given in Fig.~\ref{fig:key-AES}.

\subsection{Rebound Attack}
\begin{figure}[htbp]
    \centering
    \includegraphics[width=0.6\linewidth]{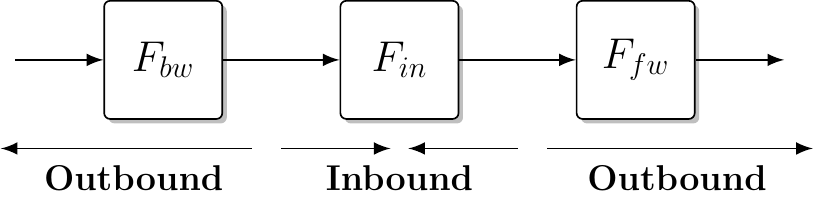}
    \caption{The framework of the rebound attack.}
    \label{fig:rebound}
\end{figure}

The rebound attack was introduced by Mendel \etal~\cite{mendel_rebound}. As illustrated in Fig.~\ref{fig:rebound}, it divides the differential trail of a block cipher or permutation $F$ into three consecutive components,
\[
F=F_{\mathrm{fw}}\circ F_{\mathrm{in}}\circ F_{\mathrm{bw}},
\]
and consists of a deterministic \emph{inbound phase} and a probabilistic \emph{outbound phase}.

\begin{itemize}
    \item \textbf{Inbound phase.} The attacker uses the available degrees of freedom together with a meet-in-the-middle technique to efficiently satisfy the low-probability differential transitions within $F_{\mathrm{in}}$. The solutions obtained in this phase are referred to as starting points for the outbound phase. The available degrees of freedom determine the number of starting points that can be generated.

    \item \textbf{Outbound phase.} Each starting point obtained from the inbound phase is propagated backward through $F_{\mathrm{bw}}$ and forward through $F_{\mathrm{fw}}$. The attacker then checks whether the resulting pair satisfies the remaining differential conditions. Since these conditions are fulfilled probabilistically, sufficiently many starting points are tested in a brute-force manner until a valid pair is found.
\end{itemize}

\subsection{Chosen-Key Distinguisher}
Let $E_K$ be a block cipher $\colon \{0,1\}^n \to \{0,1\}^n$ with a key $K \in \{0,1\}^m$. Given two truncated difference vector spaces $\Delta_{IN}$ of dimension $|\Delta_{IN}|$, $\Delta_{OUT}$ of dimension $|\Delta_{OUT}|$, and a differential
characteristic for the related-key $K' = K \oplus \Delta_K$, chosen-key distinguisher against $E_K$ aims to find a pair of input $(x, x')$ such that $x \oplus x' \in \Delta_{IN}$ and $E_K(x) \oplus E_{K'}(x') \in \Delta_{OUT}$ with an algorithm solved faster than the complexity of the generic algorithm in Theorem \ref{the:LBD}.

\begin{theorem}[Limited Birthday Bound \cite{gilbert_supersbox}]
\label{the:LBD}
    There exists an algorithm for finding a limited birthday pair by querying to permutation $f: \{0,1\}^n \to \{0,1\}^n$ and its inverse mapping $f^{-1}$ in time:
    $$
        \max \{2^{\frac{n + 1 - \max\{|\Delta_{IN}|, |\Delta_{OUT}|\}}{2}}, 2^{n + 1 - (|\Delta_{IN}| + |\Delta_{OUT}|)}\}
    $$
    and using
    $$
    \min \{2^{|\Delta_{IN}|}, 2^{|\Delta_{OUT}|}\}
    $$
    classical random access memory.
\end{theorem}

\subsection{Hashing Modes}
\begin{figure}[htbp]
    \centering
    \includegraphics[width=0.7\linewidth]{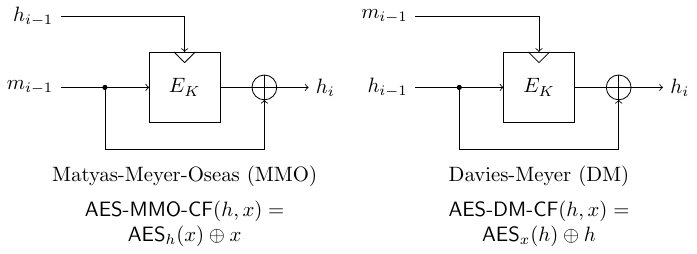}
    \caption{The Davies--Meyer and Matyas--Meyer--Oseas hash modes.}
    \label{fig:hash_modes}
\end{figure}

Two commonly used hashing modes to construct a compression function from a block cipher are the Davies--Meyer ({\sf DM}) mode and the Matyas--Meyer--Oseas ({\sf MMO}) mode.
In the {\sf DM} mode, the message block $m_i$ directly serves as the secret key, while the the previous chaining value \(h_{i-1}\) is considered as plaintext and is fed forward to the output:
\[
h_i=E_{m_i}(h_{i-1})\oplus h_{i-1}.
\]
In the {\sf MMO} mode, the roles of the message block and chaining value are exchanged:
\[
h_i=E_{h_{i-1}}(m_i)\oplus m_i.
\]
Hence, by denoting the plaintext and key inputs of the block cipher by \(P\) and \(K\), respectively, both modes can be represented by the common algebraic form
\[
H(P,K)=E_K(P)\oplus P.
\]
The structures of the two hashing modes are illustrated in
Fig.~\ref{fig:hash_modes}.

\section{Practical Chosen-Key Distinguishers on \aes}
\label{sec:CK-AES}
\newcommand{\zb}[1]{\textcolor{black!35}{#1}}
\newcommand{\hb}[1]{\textcolor{red!70!black}{\bfseries #1}}
\newcommand{\bb}[1]{\textcolor{blue!65!black}{\bfseries #1}}

Table~\ref{tab:ck-vectors} presents verified chosen-key distinguishing pairs for $9$-round \textsf{AES-128}, full $12$-round \textsf{AES-192}, and full $14$-round \textsf{AES-256}. Each pair conforms to the input/output difference specifications in Table~\ref{tab:aes-rd} and achieves practical complexity well below the corresponding limited birthday bound in Theorem~\ref{the:LBD}.

\begin{table}[htbp]
  \centering
  \caption{Verified practical chosen-key distinguishing pairs on \aes{} matching the specifications in Table~\ref{tab:aes-rd}. Highlighting mirrors Table~\ref{tab:aes-rd} (\hb{red}: $127$-value bytes; \bb{blue}: $255$-value or correlated bytes; \zb{gray}: zero bytes).}
  \label{tab:ck-vectors}
  \renewcommand{\arraystretch}{1.12}
  {\footnotesize
  \begin{tabular}{@{}l@{\qquad}l@{}}
    \toprule
    \multicolumn{2}{@{}l}{\textbf{9-Round \textsf{AES-128}} \hfill Time: $2^{43.8}$, Memory: $2^{16}$, Ideal Bound: $2^{68}$} \\
    \midrule
    $K$         & \texttt{6EADF5FE 7F91ED97 30004682 FDAD3B10} \\
    $K'$        & \texttt{DDADF5FE 7F91ED97 96F43CF8 FD233B10} \\
    $\Delta K$  & \texttt{B3\zb{000000} \zb{00000000} A6F47A7A \zb{00}8E\zb{0000}} \\
    $P$         & \texttt{A9247E55 D61B391E DB0CDA98 7BEDEFC0} \\
    $P'$        & \texttt{1A957E55 D61B5A1E 7DF8A0B2 F8ACEFC0} \\
    $\Delta P$  & \texttt{B3\bb{B1}\zb{0000} \zb{0000}\bb{63}\zb{00} A6F47A\bb{2A} \bb{83}\hb{41}\zb{0000}} \\
    $C$         & \texttt{9FDA0183 D9381857 F89310AC ADD51726} \\
    $C'$        & \texttt{E7597BF9 A15C622D 80D56AD6 D5AF6D5C} \\
    $\Delta C$  & \texttt{78\hb{83}7A7A 78\hb{64}7A7A 78\hb{46}7A7A 787A7A7A} \\
    \midrule
    \multicolumn{2}{@{}l}{\textbf{Full 12-Round \textsf{AES-192}} \hfill Time: $2^{40}$, Memory: $2^{28}$, Ideal Bound: $2^{62}$} \\
    \midrule
    $K$         & \texttt{D9EFAB17 1B31A16B 1EC89D9F A5828823} \\
                & \texttt{5032B4CE CD663A91} \\
    $K'$        & \texttt{D028970D 330A9A26 36F3A6D2 D3B9B36E} \\
                & \texttt{0E32B4CE BB5D01DC} \\
    $\Delta K$  & \texttt{09C73C1A 283B3B4D 283B3B4D 763B3B4D} \\
                & \texttt{5E\zb{000000} 763B3B4D} \\
    $P$         & \texttt{4918B638 AF36EEF6 5EEB92ED 1114EA06} \\
    $P'$        & \texttt{40DF8A22 4A0DD5BB 97D0A9A0 672FD14B} \\
    $\Delta P$  & \texttt{09C73C1A \hb{E5}3B3B4D \hb{C9}3B3B4D 763B3B4D} \\
    $C$         & \texttt{03120874 30CFD66F DCE55AE9 D7B7445B} \\
    $C'$        & \texttt{9B42CA9F 729F4577 9C2598F1 A9E78643} \\
    $\Delta C$  & \texttt{\hb{98}50C2\bb{EB} \hb{42}50\bb{93}18 \hb{40}\bb{C0}C218 \bb{7E}50C218} \\
    \midrule
    \multicolumn{2}{@{}l}{\textbf{Full 14-Round \textsf{AES-256}} \hfill Time: $2^{36}$, Memory: $2^{24}$, Ideal Bound: $2^{87}$} \\
    \midrule
    $K = K_0 \parallel K_1$
                & \texttt{FA0312C1 E2D68EE0 D63C8933 5E272A7B} \\
                & \texttt{1AFA2CAF F5CDAAA3 ED15F8C5 D81A7AD9} \\
    $K' = K_0' \parallel K_1'$
                & \texttt{744455C1 E2D68EE0 587BCE33 5E272A7B} \\
                & \texttt{1A3E4ECD 53CDAAA3 4BD19AA7 D81A7AD9} \\
    $\Delta K$  & \texttt{8E4747\zb{00} \zb{00000000} 8E4747\zb{00} \zb{00000000}} \\
                & \texttt{\zb{00}C46262 A6\zb{000000} A6C46262 \zb{00000000}} \\
    $P$         & \texttt{572451CD 96A525A5 E8405E42 9A52A143} \\
    $P'$        & \texttt{D96316CD 96A525A5 66071942 9A5AA143} \\
    $\Delta P$  & \texttt{8E4747\zb{00} \zb{00000000} 8E4747\zb{00} \zb{00}\hb{08}\zb{0000}} \\
    $C$         & \texttt{BA206754 4E660D74 ABD43D42 6A7424D4} \\
    $C'$        & \texttt{7067204C F4214A6C 84937A5A A73363CC} \\
    $\Delta C$  & \texttt{\hb{CA}4747\bb{18} \hb{BA}4747\bb{18} \hb{2F}4747\bb{18} \hb{CD}4747\bb{18}} \\
    \bottomrule
  \end{tabular}}
\end{table}

{
\begin{table}[htbp]
\centering
\begin{threeparttable}
\caption{Specification of Related-Key Distinguishers for \aes}
\label{tab:aes-rd}
\small
\begin{tabular}{lccc}
\toprule
\multicolumn{4}{c}{\textbf{9-Round \textsf{AES-128}} with { MC} at the last round} \\
\multicolumn{4}{c}{$|\Delta_{IN}| = 127 \cdot (2^8 - 1)^4 \approx 2^{39},~|\Delta_{OUT}| = 127^3 \approx 2^{21}$} \\
\midrule
$\Delta P$ & \texttt{B3**00000000**0028F47A****??0000} & $\Delta C^{\ddagger}$ & \texttt{\textcolor{red}{????????}\textcolor{blue}{????????}\textcolor{orange}{????????}787A7A7A} \\
\midrule
\multicolumn{4}{c}{\textbf{12-Round \textsf{AES-192}}} \\
\multicolumn{4}{c}{$|\Delta_{IN}| = 127^2 \approx 2^{14},~|\Delta_{OUT}| = (2^8 - 1)^4 \cdot 127^3 \approx 2^{53}$} \\
\midrule
 $\Delta P$ & \texttt{09C73C1A??3B3B4D??3B3B4D763B3B4D} & $\Delta C$ & \texttt{??50C2**??50**18??**C218**50C218} \\
\midrule
\multicolumn{4}{c}{\textbf{14-Round \textsf{AES-256}}} \\
\multicolumn{4}{c}{$|\Delta_{IN}| = 127 \approx 2^{7},~|\Delta_{OUT}| = 127^4 \approx 2^{28}$} \\
\midrule
$\Delta P$ & \texttt{8E474700000000008E47470000??0000} & $\Delta C$ & \texttt{??4747C9??000000??000000??000000} \\
\bottomrule
\end{tabular}
    \begin{tablenotes}
      \footnotesize
      \item[??:] input (resp. output) difference is fixed, then only 127 output (resp. input) differences are reachable.
      \item[**:] any non-zero difference can be reached.
      \item[$\ddagger\ $:] differences shown in the same color originate from one same byte 
    \end{tablenotes}
  \end{threeparttable}
\end{table}
}

\section{Chosen-Key Distinguishers on {\textsf{Rijndael-256}}}
\label{sec:CK-rijndael}
We instantiate our MitM-GnD rebound framework on \textsf{Rijndael-256}. Table~\ref{tab:r256-ck-vector} presents a practically verified chosen-key distinguishing pair for $8$-round \textsf{Rijndael-256}. Table~\ref{tab:r256-rd} summarizes the fixed-$\Delta K_0$ input/output difference specifications and limited birthday bounds (Theorem~\ref{the:LBD}) for both the practical $8$-round distinguisher and our $13$-round distinguisher.

\begin{table}[htbp]
  \centering
  \caption{Verified practical chosen-key distinguishing pair on $8$-round \textsf{Rijndael-256} matching the specification in Table~\ref{tab:r256-rd}. (\hb{red}: $127$-value bytes; \bb{blue}: correlated bytes bounded by $255$ values; \zb{gray}: zero bytes).}
  \label{tab:r256-ck-vector}
  \renewcommand{\arraystretch}{1.12}
  {\footnotesize
  \begin{tabular}{@{}l@{\qquad}l@{}}
    \toprule
    \multicolumn{2}{@{}l}{\textbf{8-Round \textsf{Rijndael-256}} \hfill Time: $2^{26.64}$, Memory: $2^{18.6}$, Ideal Bound: $2^{148.15}$} \\
    \midrule
    $K$         & \texttt{D4D96F4A 4EB63213 306BD9FB AB2AFC63} \\
                & \texttt{B6D706AF E675F8FB 2A4955E1 82CDEE00} \\
    $K'$        & \texttt{D4D9E14E 4EB6BC17 306B57FF AB2AFC63} \\
                & \texttt{B6D706AF E675F8FB 2A4955E1 87CDEE53} \\
    $\Delta K$  & \texttt{\zb{0000}8E04 \zb{0000}8E04 \zb{0000}8E04 \zb{00000000}} \\
                & \texttt{\zb{00000000} \zb{00000000} \zb{00000000} 05\zb{0000}53} \\
    $P$         & \texttt{B55B3F1C 6C6541CB 3FF72DD8 B94110BE} \\
                & \texttt{C6B940A7 B8AB3266 1C95637E EE447CB7} \\
    $P'$        & \texttt{B53EB118 4565CFCF 3F009EDC B94110B8} \\
                & \texttt{C6B906A7 B8AB3241 1C95637E 6F447CE4} \\
    $\Delta P$  & \texttt{\zb{00}\hb{65}8E04 \hb{29}\zb{00}8E04 \zb{00}\hb{F7}\hb{B3}04 \zb{000000}\hb{06}} \\
                & \texttt{\zb{0000}\hb{46}\zb{00} \zb{000000}\hb{27} \zb{00000000} \hb{81}\zb{0000}53} \\
    $C$         & \texttt{944243FE 8ADD6E8D BD0DCB03 9F52E295} \\
                & \texttt{F2F4AF7E 528A0066 682277C5 FADE5C74} \\
    $C'$        & \texttt{944243FE 8ADD6E85 BD0DCB03 9F52E2FC} \\
                & \texttt{F2F441D2 528A0004 68DD7705 78DE5C74} \\
    $\Delta C$  & \texttt{\zb{00000000} \zb{000000}08 \zb{00000000} \zb{000000}\bb{69}} \\
                & \texttt{\zb{0000}\bb{EE}\hb{AC} \zb{000000}\hb{62} \zb{00}\bb{FF}\zb{00}\hb{C0} \bb{82}\zb{000000}} \\
    \bottomrule
  \end{tabular}}
\end{table}

\begin{table}[htbp]
  \centering
  \begin{threeparttable}
  \caption{Specifications of thechosen-key distinguishers on \textsf{Rijndael-256} and their limited birthday bounds (Theorem~\ref{the:LBD}, $n=256$).}
  \label{tab:r256-rd}
  \renewcommand{\arraystretch}{1.15}
  {\footnotesize
  \begin{tabular}{@{}l@{\quad}l@{}}
    \toprule
    \multicolumn{2}{c}{\textbf{8-Round \textsf{Rijndael-256}}} \\
    \multicolumn{2}{c}{$|\Delta_{\mathrm{IN}}| = 127^8 \approx 2^{55.91},\quad |\Delta_{\mathrm{OUT}}| \le 127^3 \cdot (2^8 - 1)^4 \approx 2^{52.94}$} \\
    \midrule
    $\Delta K$ & \texttt{\zb{0000}8E04 \zb{0000}8E04 \zb{0000}8E04 \zb{00000000} \zb{00000000} \zb{00000000} \zb{00000000} 05\zb{0000}53} \\
    $\Delta P$ & \texttt{\zb{00}{??}8E04 {??}\zb{00}8E04 \zb{00}{??}{??}04 \zb{000000}{??} \zb{0000}{??}\zb{00} \zb{000000}{??} \zb{00000000} {??}\zb{0000}53} \\
    $\Delta C$ & \texttt{\zb{00000000} \zb{000000}08 \zb{00000000} \zb{000000}{**} \zb{0000}{**}{??} \zb{000000}{??} \zb{00}{**}\zb{00}{??} {**}\zb{000000}} \\
    \midrule
    \multicolumn{2}{c}{\textbf{13-Round \textsf{Rijndael-256}}} \\
    \multicolumn{2}{c}{$|\Delta_{\mathrm{IN}}| = 127^8 \approx 2^{55.91},\quad |\Delta_{\mathrm{OUT}}| = 127^4 \approx 2^{27.95}$} \\
    \midrule
    $\Delta K$ & \texttt{\zb{0000}E3\zb{00} 535345A6 \zb{00000000} \zb{00000000} 47\zb{00}C9\zb{00} C98E474F \zb{000000}08 \zb{000000}08} \\
    $\Delta P$ & \texttt{{??}\zb{00}E3\zb{00} 53{??}45A6 \zb{00000000} \zb{0000}{??}\zb{00} 47\zb{00}C9{??} C9{??}47{??} \zb{000000}{??} \zb{000000}{??}} \\
    $\Delta C$ & \texttt{5353A6{??} 5353A6{??} 5353A6{??} 5353A6{??} 8E8EF44F 8E8EF447 8E8EF44F 8E8EF447} \\
    \bottomrule
  \end{tabular}}
  \begin{tablenotes}
    \footnotesize
    \item[{??}:] input (resp. output) difference is fixed, then only 127 output (resp. input) differences are reachable.
    \item[{**}:] Non-zero byte taking at most $255$ values.
  \end{tablenotes}
  \end{threeparttable}
\end{table}

\section{Practical Free-Start Collision Attack on 12-Round \sf{AES-256-DM}}
\label{sec:FS-AES}
Table~\ref{tab:fs-vector} gives a verified $128$-bit free-start collision for $12$-round \textsf{AES-256-DM}, where $H(P,K) = E_K^{(12)}(P) \oplus P$. As summarized in Table~\ref{tab:summary}, the attack achieves time complexity $2^{36}$ and memory complexity $2^{32}$, well below the generic birthday bound of $2^{64}$.

\begin{table}[htbp]
  \centering
  \caption{Verified $128$-bit free-start collision for $12$-round \textsf{AES-256-DM}. Matching active differences $\Delta P = \Delta C$ are highlighted in \hb{red} and the colliding digest in \bb{blue}.}
  \label{tab:fs-vector}
  \renewcommand{\arraystretch}{1.12}
  {\footnotesize
  \begin{tabular}{@{}l@{\qquad}l@{}}
    \toprule
    \textbf{Quantity} & \textbf{Hexadecimal Value (Column-Major)} \\
    \midrule
    $K = K_0 \parallel K_1$
      & \texttt{84350BEC 26832C0B F566C3D5 84657C24} \\
      & \texttt{6E0E690C 28126E50 F4BF076F 74A8D5E8} \\
    $K' = K_0' \parallel K_1'$
      & \texttt{8D3D13FC 27832C0B FD6EDBC5 84657C24} \\
      & \texttt{5111762D 170D7171 F4BF076F 74A8D5E8} \\
    $\Delta K$
      & \texttt{09081810 01\zb{000000} 08081810 \zb{00000000}} \\
      & \texttt{3F1F1F21 3F1F1F21 \zb{00000000} \zb{00000000}} \\
    \midrule
    $P$        & \texttt{D4F082C8 23BC74F1 229502F8 4A1ECE26} \\
    $P'$       & \texttt{D5F082C8 22BC74F1 239502F8 4B1ECE26} \\
    $\Delta P$ & \texttt{\hb{01}\zb{000000} \hb{01}\zb{000000} \hb{01}\zb{000000} \hb{01}\zb{000000}} \\
    \midrule
    $C$        & \texttt{1F974693 A684EDD7 32EF2F47 58402B5A} \\
    $C'$       & \texttt{1E974693 A784EDD7 33EF2F47 59402B5A} \\
    $\Delta C$ & \texttt{\hb{01}\zb{000000} \hb{01}\zb{000000} \hb{01}\zb{000000} \hb{01}\zb{000000}} \\
    \midrule
    $H(P,K) = H(P',K')$ & \texttt{\bb{CB67C45B 85389926 107A2DBF 125EE57C}} \\
    $\Delta H$          & \texttt{\zb{00000000 00000000 00000000 00000000}} \\
    \bottomrule
  \end{tabular}}
\end{table}







\bibliographystyle{plain}
\bibliography{bib}


\end{document}